%% file: main.tex
\pdfoutput=1
\documentclass[10pt,journal,twoside]{IEEEtran}
\usepackage{cite}
\usepackage{amsmath,amssymb,amsfonts}
\usepackage{graphicx}
\usepackage{textcomp}
\usepackage{url}
\usepackage{flushend}
\usepackage[hidelinks]{hyperref}
\hypersetup{
  pdftitle={Deep-Active-Subspace-Based Robust Optimization of Permanent Magnet Machines Under High-Dimensional Structured Uncertainty},
  pdfauthor={Weihao Lyu, Xueyan Wang, Yixiao Peng, Jie Pang, Jianqiang Dong, Hang Zhao},
  pdfsubject={Computational engineering and surrogate modeling},
  pdfkeywords={active subspaces, uncertainty quantification, robust optimization, permanent magnet machines}
}

\begin{document}
\markboth{Preprint}{Lyu et al. --- Robust Optimization of Permanent Magnet Machines Under Structured Uncertainty}

\title{Deep-Active-Subspace-Based Robust Optimization of Permanent Magnet Machines Under High-Dimensional Structured Uncertainty}

\author{Weihao~Lyu, Xueyan~Wang, Yixiao~Peng, Jie~Pang, Jianqiang~Dong, and Hang~Zhao%
\thanks{All authors are with The Hong Kong University of Science and Technology (Guangzhou), Guangzhou, China. Corresponding author: Hang Zhao (e-mail: hangzhao@hkust-gz.edu.cn).}%
\thanks{This work was supported by the National Natural Science Foundation of China under Grant 52407066 and the Guangdong Science and Technology Program under Grant 2025A0505020029.}}

\maketitle

\begin{abstract}
Robust optimization of permanent magnet machines requires predicting how manufacturing deviations affect torque and loss at a fixed design. A surrogate can predict both quantities accurately across designs yet miss the smaller fluctuations within each design. We develop a dual-stream deep active subspace method (DS-DASM) for this task. One stream projects geometry and operating variables into a low-dimensional space. The other projects deviations in remanence and magnetization angle for individual magnet segments. A gate uses features from the first stream to reweight those from the second. Reduced QR factorization maintains orthonormal projection bases and shortens training relative to the tested Gram--Schmidt implementation. We evaluate the method on a Halbach machine with 170 inputs using finite-element analysis (FEA) for 1000 manufacturing scenarios at each of three designs. Pooled mean absolute percentage errors are 0.73\% for torque and 2.58\% for total loss. With the same network backbone and latent dimension, separating the streams without gating reduces the centered root-mean-square error by 64.4\% to 72.2\% for torque and 73.6\% to 81.4\% for loss relative to a single stream. Gating further reduces this error in five of the six design--response pairs. In a separate paired FEA study, the optimized design has lower torque variability but higher mean torque, mean loss, and loss variability than its reference. Prototype measurements support the FEA predictions of back-EMF waveform shape and loaded torque at the tested operating points.
\end{abstract}


\section{Introduction}
\label{sec:introduction}
\IEEEPARstart{P}{ermanent} magnet (PM) machines provide high torque density and efficiency for propulsion and actuation \cite{wang_design_2013,bramerdorfer_modern_2018}. Nominal optimization evaluates candidate designs assuming ideal manufacturing dimensions. Physical motors, however, inevitably exhibit dimensional, remanence, and magnetization-direction deviations that degrade torque and elevate losses \cite{ma_application-oriented_2018,zhang_computationally_2022,wu_performance-reliability-oriented_2025,du_reliability-based_2024}. Moreover, certain geometries exhibit pronounced sensitivity to these errors despite having comparable nominal performance.

Such sensitivity to manufacturing tolerances manifests across diverse PM machine topologies: for instance, magnet tolerances induce severe cogging torque in surface-mounted PM motors \cite{yang_methods_2021}, whereas magnetization vector deviations exacerbate torque ripple and vibration in hybrid-PM motors \cite{wu_performance-reliability-oriented_2025}. Similar sensitivity challenges arise in the rotor design of V-type interior-PM traction motors \cite{cheng_design_2024}. The Halbach machine studied here provides another compelling example: Halbach arrays concentrate air-gap flux for high power density, and segmentation suppresses eddy-current loss \cite{wang_reduction_2019}. However, describing segment-level remanence and angle errors alongside dimensional tolerances yields a high-dimensional uncertainty space. Robust optimization is therefore required to identify geometries that balance high nominal performance with minimal stochastic dispersion.

For each candidate geometry, robustness assessment requires torque and loss calculations for many combinations of these errors. Monte Carlo analysis samples these combinations, but evaluating every sample by finite-element analysis (FEA) makes optimization expensive \cite{zhang_computationally_2022}. A surrogate model learns from FEA samples and predicts torque and loss for new inputs without another field simulation \cite{forrester_engineering_2008,pan_accurate_2023}. Response surfaces and Kriging are common examples \cite{xiang_multilevel_2016,zhang_computationally_2022}. As the number of inputs grows, however, the available training samples cover fewer of their possible combinations, making accurate prediction harder.

Reducing the number of model inputs can ease this training difficulty. Sensitivity screening retains the most influential variables \cite{saltelli_global_2008,yang_methods_2021,wu_robust_2022}, but discarding individually weak variables may lose their combined effect. Active subspace methods (ASMs) instead form a few weighted combinations of the original variables \cite{constantine_active_2015}. The weights depend on response gradients, which describe how the output changes with each input. Estimating these gradients by finite differences requires changing each input in turn and running FEA again at every sampled point. The number of additional simulations therefore grows with the number of inputs. The deep active subspace method (DASM) avoids these extra runs by learning an orthogonal projection and a neural network directly from input--output samples \cite{tripathy_deep_2019,edeling_deep_2023,pang_data-driven_2025,zhao_research_2025}.

However, the original single-stream DASM compresses macroscopic design/operating parameters and microscopic magnet deviations into a unified set of projection coordinates. If geometry variations produce substantially larger torque or loss variations than magnet errors, training may prioritize geometric effects to reduce overall prediction error. The projection may then lose magnetic-error information, leading to inaccurate predictions of performance variation and incorrect robustness comparisons.

To this end, we develop a dual-stream deep active subspace method (DS-DASM), giving each input group its own projection. The groups still interact: the same remanence error can affect torque differently across geometries or operating points. Simply combining the streams leaves this dependence to the prediction network. A learned gate therefore uses geometry/operating features to weight magnetic features before prediction, expressing this dependence explicitly. Comparisons with single-stream and ungated models test whether these choices improve the prediction of manufacturing-induced torque and loss variation.

The main contributions are:
\begin{enumerate}
\item A dual-stream architecture decoupling macro geometry/operating variables from micro magnet errors. A learned macro-conditioned gate explicitly models state-dependent defect sensitivity without heuristic variable screening.
\item Reduced QR maintains orthonormal bases at lower training cost than the tested Gram--Schmidt (GS) implementation, with a local perturbation bound under stated conditions.
\end{enumerate}

Sections~\ref{sec:problem} and~\ref{sec:framework} present the problem and method. Section~\ref{sec:case} compares the network architectures and computational costs on a 170-input Halbach case. Section~\ref{sec:fea_validation} then tests the predicted manufacturing variation and local sensitivities against FEA. Finally, Section~\ref{sec:experiments} compares FEA with prototype operating measurements.

\section{Problem Formulation}
\label{sec:problem}
\subsection{Design Variables, Operating Conditions and Manufacturing Deviations}
For a designated permanent-magnet motor topology, let the machine geometry be parameterized by nominal dimensions $\mathbf d$ within a bounded design domain $\mathcal D$, evaluated under prescribed operating conditions $\mathbf c$. Manufacturing deviations $\mathbf u$ follow a specified joint density $p_{\mathbf u}$. For example, an air gap $g_0$ becomes $g_0+\Delta g$, and a magnetization angle $\theta_{0j}$ becomes $\theta_{0j}+\Delta\theta_j$. The mapping $\mathcal H$ applies these deviations to form the physical FEA inputs:
\begin{equation}
 \mathbf x^{phys}=\mathcal H(\mathbf d,\mathbf u;\mathbf c),\qquad
 \mathbf t(\mathbf d,\mathbf u;\mathbf c)=\mathcal F(\mathbf x^{phys}).
 \label{eq:physical_problem}
\end{equation}
Here $\mathcal F$ returns responses $\mathbf t$, such as torque and loss components. The design bounds restrict the optimizer's choices; $p_{\mathbf u}$ describes manufacturing variation at each choice. Varying $\mathbf u$ at fixed $\mathbf d$ and $\mathbf c$ gives that design's performance distribution.

\begin{figure}[!t]\centering
\includegraphics[width=0.98\columnwidth]{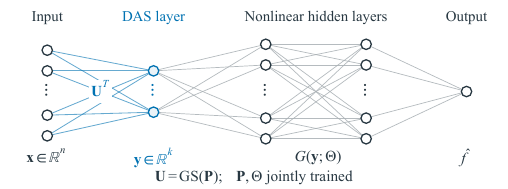}
\caption{Single-stream DASM: GS projection and neural regressor \cite{edeling_deep_2023}.}
\label{fig:single_stream_operators}
\end{figure}

The network separates these physical inputs into geometry/operating inputs (macro) and individual-magnet inputs (micro). Manufacturing deviations affect both groups: gap and axial-length errors enter the macro group; remanence and angle errors enter the micro group. Thus, the two network groups do not separate design variables from manufacturing deviations.

\subsection{Robust Design Objectives and Surrogate Requirements}
For a scalar response $Y$, its mean and variance at a fixed design are
\begin{equation}
 \mu_Y(\mathbf d)=\mathbb E_{\mathbf u}[Y(\mathbf d,\mathbf u;\mathbf c)],\qquad
 \sigma_Y^2(\mathbf d)=\mathbb E_{\mathbf u}[(Y-\mu_Y(\mathbf d))^2].
 \label{eq:conditional_moments}
\end{equation}
The standard deviation (SD) is $\sigma_Y=\sqrt{\sigma_Y^2}$. Tail measures assess the largest torque drops or loss increases. Robust optimization selects a design using such statistics:
\begin{equation}
 \begin{aligned}
 &\underset{\mathbf d\in\mathcal D}{\operatorname{minimize}}\quad\boldsymbol\Phi(\mathbf d),\\
 &\text{subject to}\quad G_j(\mathbf d)\le0,\qquad E_\ell(\mathbf d)=0.
 \end{aligned}
 \label{eq:generic_robust_problem}
\end{equation}
Here $\boldsymbol\Phi$ collects the chosen objectives, such as adverse-tail loss or response SDs. The inequalities $G_j$ impose limits such as allowable current density; the equalities $E_\ell$ can impose common mean performance. All statistics use the same prescribed $\mathbf c$ and $p_{\mathbf u}$ across candidate designs.

Two studies employ this formulation: a conditional value-at-risk (CVaR) optimization yielding torque--loss Pareto references, and a local study minimizing SDs at matched means to isolate fluctuation reduction. Both require intensive evaluations per candidate geometry, demanding accurate surrogate resolution of manufacturing-induced local dispersion.

\section{Proposed DS-DASM Framework}
\label{sec:framework}
DS-DASM establishes an end-to-end differentiable surrogate from high-dimensional FEA datasets by jointly optimizing decoupled linear projections and a nonlinear gated regressor. Separate projections form macro coordinates and compressed micro coordinates. A macro-conditioned gate modulates the microscopic features, which are concatenated with macroscopic coordinates and passed to a deep residual regressor. Model training minimizes the empirical squared-error loss in Eq.~(\ref{eq:dual_loss}) via backpropagation, simultaneously updating projection weights, gate layers, and regressor parameters. Exact column orthonormality is enforced at each forward pass via reduced QR factorization, maintaining strict orthonormal projection bases without heuristic penalty terms.

\subsection{Original Active Subspace Method (ASM)}
For a response $f(\mathbf x)$ with $n$ inputs, ASM identifies dominant directions from its gradient covariance \cite{constantine_active_2015, pang_data-driven_2025}:
\begin{equation}
	\mathbf{C} = \mathbb{E} [(\nabla_{\mathbf{x}} f)(\nabla_{\mathbf{x}} f)^T] = \int(\nabla_{\mathbf{x}} f)(\nabla_{\mathbf{x}} f)^T \rho(\mathbf{x}) d\mathbf{x}
\end{equation}
where $\rho$ is the sampling density. Eigenvectors with large eigenvalues identify directions of greater average sensitivity. If the remaining eigenvalues are small, the first $k$ eigenvectors $\mathbf W_1\in\mathbb R^{n\times k}$ give
\begin{equation}
	f(\mathbf{x}) \approx g(\mathbf{W}_1^T \mathbf{x}).
\end{equation}
For black-box FEA, a forward-difference gradient uses
\begin{equation}
 \partial_j f(\mathbf x)\approx\frac{f(\mathbf x+h_j\mathbf e_j)-f(\mathbf x)}{h_j},
 \label{eq:asm_fd_cost}
\end{equation}
where $\mathbf e_j$ selects input $j$ and $h_j$ is its step. Perturbing each input in turn requires $n+1$ FEA solutions per sampling point, sharing the base solution. This cost grows with $n$, motivating a learned projection when adjoint gradients are unavailable \cite{lopez-torres_computationally_2018}.

\subsection{From ASM to a Learned Projection}
DASM replaces the computationally intractable finite differences of traditional ASM with supervised end-to-end learning from precalculated FEA pairs \cite{tripathy_deep_2019}. Rather than executing $n+1$ solves per point, DASM parameterizes the active subspace as a trainable linear layer $\mathbf U$ coupled to a deep regressor. Joint optimization via backpropagation discovers low-dimensional projection coordinates that effectively capture response variations without explicit gradient sampling. Inputs are standardized as $\mathbf x=\mathbf D_x^{-1}(\mathbf x^{phys}-\boldsymbol\mu_x)$ using training-set statistics. The original DASM formulation is
\begin{equation}
 \hat f(\mathbf x)=\mathcal G(\mathbf U^T\mathbf x;\mathbf\Theta),\qquad
 \mathbf U=\mathrm{Orth}(\mathbf P),\quad \mathbf U^T\mathbf U=\mathbf I_k,
 \label{eq:classical_dasm}
\end{equation}
where $\mathbf P\in\mathbb R^{n\times k}$ contains trainable projection parameters and $\mathbf\Theta$ contains the regressor parameters (Fig.~\ref{fig:single_stream_operators}). Gram--Schmidt (GS) forms $\mathbf U$ by removing preceding directions from each column and normalizing the remainder. Nearly dependent columns leave small remainders and ill-conditioned derivatives. Modified GS and reorthogonalization improve finite-precision orthogonality \cite{daniel_reorthogonalization_1976,bjorck_loss_1992,bjorck_numerics_1994}. We examine reduced QR as an alternative, whose stability also requires full column rank.

\subsection{QR-Constrained Projection}
\label{sec:qr_method}
For each stream $s$, reduced QR of a trainable $\mathbf P_s\in\mathbb R^{n_s\times k_s}$ gives
\begin{equation}
 \mathbf P_s=\mathbf Q_s\mathbf R_s,\quad
 \mathbf W_s=\mathrm{qf}(\mathbf P_s)=\mathbf Q_s,\quad
 \mathbf Q_s^T\mathbf Q_s=\mathbf I_{k_s}.
 \label{eq:qr_factorization}
\end{equation}
Here $\mathbf R_s$ is upper triangular. QR enforces orthonormal columns at each forward pass without a penalty weight. Full-rank GS and QR yield the same basis in exact arithmetic with matching signs. Numerical orthogonality and runtime depend on implementation \cite{bjorck_solving_1967,daniel_reorthogonalization_1976,bjorck_loss_1992,bjorck_numerics_1994}.

During training, an update $\Delta\mathbf P_s$ changes the projection and hence the features seen by the regressor. We bound this change to identify when small parameter updates produce small projection changes. Positive-diagonal QR is smooth at full column rank \cite{edelman_geometry_1998,sato_cholesky_2019,da_silva_optimization_2015,altmann_riemannian_2024}. With sign threshold $\epsilon=10^{-8}$, if $\sigma_{\min}(\mathbf P_s)\ge\underline\sigma>\epsilon$ and $\|\Delta\mathbf P_s\|_2\le r<\underline\sigma-\epsilon$, then
\begin{equation}
 \|\mathrm{qf}(\mathbf P_s+\Delta\mathbf P_s)-\mathrm{qf}(\mathbf P_s)\|_F
 \le\frac{\sqrt2}{\underline\sigma-r}\|\Delta\mathbf P_s\|_F.
 \label{eq:qr_local_lipschitz}
\end{equation}
To obtain this bound, omit the stream index and write $P=QR$. For a perturbation $E$, let $V$ be the strictly lower triangular part of $Q^TER^{-1}$. The QR differential is $D\mathrm{qf}(P)[E]=(I-QQ^T)ER^{-1}+Q(V-V^T)$. Its orthogonal terms give $\|D\mathrm{qf}(P)[E]\|_F\le\sqrt2\|E\|_F/\sigma_{\min}(P)$. Integrating along $P+u\Delta P$, $0\le u\le1$, where $\sigma_{\min}\ge\underline\sigma-r$, yields (\ref{eq:qr_local_lipschitz}). The bound describes projection sensitivity during training and grows near rank loss.

\subsection{Dual Streams and Macro-Conditioned Fusion}
In a conventional single-stream projection, all inputs are compressed into a unified subspace. When response differences across geometries exceed those caused by magnet errors, minimizing overall prediction error may favor features associated with geometry. The shared projection coordinates may consequently attenuate or obscure the subtle effects of individual magnet deviations, limiting the regressor's ability to resolve manufacturing-induced output dispersion.

DS-DASM addresses this limitation by decoupling the macro and micro input domains into dedicated projection streams, reserving isolated coordinates for the 156-dimensional magnet deviations. Furthermore, in physical machines, local magnetic defects interact nonlinearly with the global magnetic state: for example, identical remanence errors induce disparate flux perturbations depending on whether adjacent stator teeth operate in linear or saturated regimes. Motivated by this state-dependent behavior, a macro-conditioned gate uses the macroscopic coordinates to dynamically rescale the microscopic features. This allows the predicted influence of localized manufacturing defects to depend explicitly on the machine's geometric and operating state, with quantitative prediction gains confirmed by controlled ablations.

\begin{figure}[!t]\centering
\includegraphics[width=0.98\columnwidth]{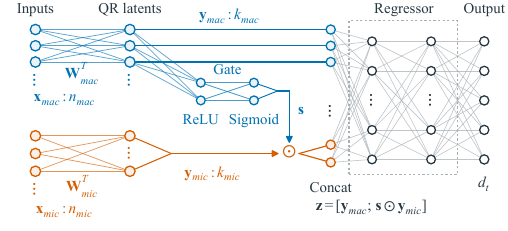}
\caption{DS-DASM with QR projections and macro-conditioned gating.}
\label{fig:dual_stream_fusion}
\end{figure}

For the two input groups $s\in\{mac,mic\}$ in Section~\ref{sec:problem}, standardized inputs $\mathbf x_s=\mathbf D_{x,s}^{-1}(\mathbf x_s^{phys}-\boldsymbol\mu_{x,s})$ are projected as
\begin{equation}
	\mathbf{y}_{mac}=\mathbf{W}_{mac}^{T}\mathbf{x}_{mac},
	\qquad
	\mathbf{y}_{mic}=\mathbf{W}_{mic}^{T}\mathbf{x}_{mic},
	\label{eq:dual_projection}
\end{equation}
Each $\mathbf W_s\in\mathbb R^{n_s\times k_s}$ follows Eq.~(\ref{eq:qr_factorization}), mapping $n_s$ inputs to $k_s$ coordinates. The macro coordinates determine the gate weights:
\begin{equation}
	\mathbf{h}=\delta(\mathbf{A}\mathbf{y}_{mac}+\mathbf{b}_{A}),
	\qquad
	\mathbf{s}=\sigma(\mathbf{B}\mathbf{h}+\mathbf{b}_{B}),
	\label{eq:macro_gate}
\end{equation}
\begin{equation}
	\tilde{\mathbf{y}}_{mic}=\mathbf{s}\odot\mathbf{y}_{mic},
	\qquad
	\mathbf{z}=
	\begin{bmatrix}
		\mathbf{y}_{mac} \\
		\tilde{\mathbf{y}}_{mic}
	\end{bmatrix}.
	\label{eq:macro_gate_fusion}
\end{equation}
Here $\delta$ is ReLU, $\sigma$ is sigmoid and $\odot$ is elementwise multiplication. The hidden width is $r=\max(1,\lfloor k_{mac}/4\rfloor)$, with $\mathbf A\in\mathbb R^{r\times k_{mac}}$, $\mathbf B\in\mathbb R^{k_{mic}\times r}$ and matching biases. Each weight in $\mathbf s\in(0,1)^{k_{mic}}$ multiplies one magnetic coordinate. These weighted coordinates and the unchanged macro coordinates form $\mathbf z\in\mathbb R^{k_{mac}+k_{mic}}$ for the regressor $\mathcal R(\mathbf z;\mathbf\Theta)$.

After training, learned parameters remain fixed. We now bound how manufacturing-induced input changes pass through the fusion, accounting for both streams. ReLU and sigmoid give $L_g\le\|\mathbf B\|_2\|\mathbf A\|_2/4$ for the gate's Lipschitz constant. Finite coordinate changes satisfy
\begin{equation}
 \|\Delta\mathbf z\|_2\le
 (1+L_g\|\mathbf y_{mic}\|_2)\|\Delta\mathbf y_{mac}\|_2
 +\|\Delta\mathbf y_{mic}\|_2.
 \label{eq:fusion_stability}
\end{equation}
The identity $\Delta(\mathbf s\odot\mathbf y_{mic})=\mathbf s^{+}\odot\Delta\mathbf y_{mic}+(\mathbf s^{+}-\mathbf s)\odot\mathbf y_{mic}$, where $+$ denotes the perturbed value, gives (\ref{eq:fusion_stability}) by the triangle inequality. With only magnetic changes, $\Delta\mathbf y_{mac}=0$ and the gate weights remain fixed. Since each weight lies between zero and one, fusion cannot amplify the magnetic-coordinate change. Gap or axial-length deviations change both macro coordinates and gate weights; the first term accounts for these effects.

Physical deviations enter through $\Delta\mathbf y_s=\mathbf W_s^T\mathbf D_{x,s}^{-1}\Delta\mathbf x_s^{phys}$. Orthonormal projections do not amplify changes in standardized inputs, while the fusion bound quantifies the additional feature change caused by the macro-conditioned gate. For physical output $j$, multiplying the right-hand side of (\ref{eq:fusion_stability}) by its output scale and a local Lipschitz constant of regressor component $j$ bounds its predicted response change.

\subsection{Supervised Training and Analytical Checks}
For $N$ training pairs, FEA targets $\mathbf t_i\in\mathbb R^{d_t}$ are standardized as $\tilde{\mathbf t}_i=\mathbf D_t^{-1}(\mathbf t_i-\boldsymbol\mu_t)$ using training-set statistics. The projections, gate and regressor jointly minimize
\begin{equation}
 \mathcal L_{MSE}=\frac{1}{Nd_t}\sum_{i=1}^{N}
 \|\tilde{\mathbf t}_i-\mathcal R(\mathbf z_i;\mathbf\Theta)\|_2^2.
 \label{eq:dual_loss}
\end{equation}
The physical prediction is $\hat{\mathbf t}=\boldsymbol\mu_t+\mathbf D_t\mathcal R(\mathbf z;\mathbf\Theta)$. Single-stream models use the same MSE criterion. During optimization, network parameters remain frozen. For each candidate $\mathbf d$, sampled deviations are mapped through $\mathcal H$, standardized, and passed through the network to evaluate physical response moments and tail risks under the constraints of Section~\ref{sec:problem}.

Table~\ref{table:analytical_checks} reports double-precision checks of the analytical identities and finite perturbation bounds. The separate data package D1 records the settings and results. Section~\ref{sec:fea_validation} compares predicted fluctuations with FEA and uses ablations to assess the architecture. Improved physical robustness further requires candidate/reference FEA comparisons under common manufacturing deviations and performance requirements.

\begin{table}[!t]
\centering
\caption{Numerical checks of analytical identities}
\label{table:analytical_checks}
\footnotesize
\setlength{\tabcolsep}{2.7pt}
\renewcommand{\arraystretch}{1.02}
\begin{tabular}{p{.47\columnwidth} r r}
\hline\hline
Check & Count & Max. discrepancy\\ \hline
Normalization Jacobian & 120 & $7.94\times10^{-8}$\\
Fusion directional derivative & 120 & $9.42\times10^{-8}$\\
TensorFlow QR autodiff & 100 & $6.04\times10^{-7}$\\
Explicit QR differential & 45 & $1.80\times10^{-8}$\\
QR / fusion finite bounds & 135 / 600 & 0 violations\\
\hline\hline
\end{tabular}
\par\vspace{2pt}
\parbox{\columnwidth}{\footnotesize Normalization/fusion entries use absolute errors; QR autodiff/differential entries use scaled directional-derivative errors. Counts are numerical checks, not independent training runs or physical observations.}
\end{table}

\section{Halbach Machine Case Study}
\label{sec:case}

\subsection{Machine, Parameters and FEA Responses}

\begin{figure*}[!t]
	\centering
	\makebox[\textwidth][c]{%
		\begin{minipage}[t]{0.4136\textwidth}
			\centering
			\raggedright \fontsize{7.2}{8.2}\selectfont\rmfamily\textbf{(a)}\\[1mm]
			\centering
			\includegraphics[width=\linewidth]{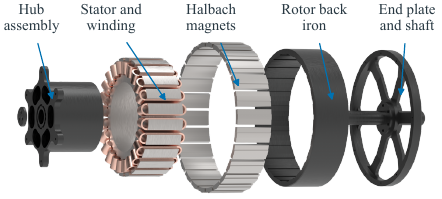}
		\end{minipage}\hspace{0.005\textwidth}%
		\begin{minipage}[t]{0.5264\textwidth}
			\centering
			\raggedright \fontsize{7.2}{8.2}\selectfont\rmfamily\textbf{(b)}\\[1mm]
			\centering
			\includegraphics[width=\linewidth,trim=14pt 4pt 14pt 4pt]{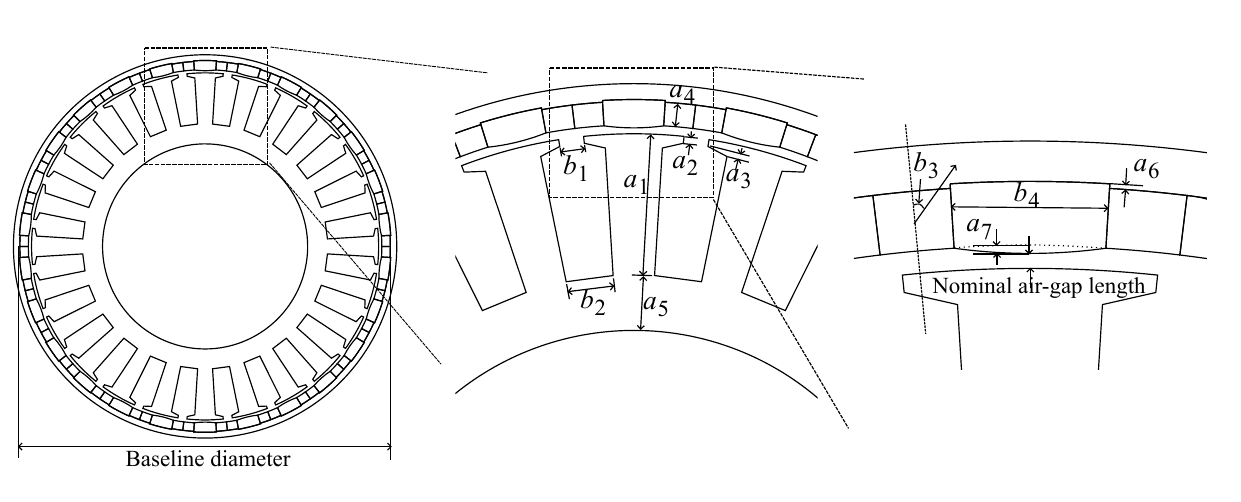}
	\end{minipage}}
	\caption{Halbach PMSM: (a) segmented rotor; (b) geometry and design variables.}
	\label{fig:machine_topology}
	\label{fig:motor_geometry}
\end{figure*}

To demonstrate and validate the capability of the proposed DS-DASM framework in handling high-dimensional structured uncertainties, a 24-slot/26-pole outer-rotor Halbach PMSM designed for eVTOL propulsion is selected as the benchmark case study (Fig.~\ref{fig:machine_topology}), featuring three discrete magnet segments per pole.

The 1000-case Latin-hypercube dataset contains 14 macro inputs and 156 micro inputs. Macro inputs comprise 11 geometric variables ($a_1$--$a_7$, $b_1$--$b_4$), RMS phase current $x_1$, axial length $x_2$ and air gap $x_3$. Micro inputs describe the magnetization-angle offsets and remanence factors of all 78 magnet segments. Table~\ref{table_vars} gives the training coverage, design bounds and manufacturing ranges.

\input{table_domains}

\subsubsection{Manufacturing distributions}
\label{sec:manufacturing_case}

Manufacturing variation includes air-gap deviation $u_1=\Delta g$, axial-length deviation $u_2=\Delta L$, and each magnet's angle offset $u_3=\Delta\theta_m$ and remanence factor $u_4=k_{Br}$. At a common temperature, the intended remanence scaling is
\begin{equation}
	B_{r,\mathrm{actual}} = k_{Br} B_{r,\mathrm{nominal}} .
	\label{eq:br_scaling}
\end{equation}

The Maxwell N42H material implements $k_{Br}$ via its permeability thermal modifier with unit coercivity multipliers, scaling both remanence and the Normal B--H slope. Static tests at 20 and 80$^\circ$C verified the remanence intercept (data package D2). The 158 deviations are modeled as independent truncated normal variables centered at nominal values with $3\sigma$ bounds matching Table~\ref{table_vars} \cite{du_first_2012}. The $\pm3^\circ$ angle bound follows reported tolerances for NdFeB Halbach wedges \cite{hoffstaetter_cbeta_2017}, while the $\pm5\%$ remanence bound encompasses the N42H datasheet spread \cite{arnold_n42h_2021}.

Optimization adjusts the 11 geometric variables at 8 A RMS, a nominal air gap of 1.0 mm and an axial length of 50.0 mm. Manufacturing evaluation then applies the 158 deviations to each design.

\subsubsection{FEA responses}
The 2-D transient Maxwell model uses 1000 rpm. Second-electrical-cycle averages provide the five network targets
\begin{equation}
 \mathbf t=[T_{avg},\,P_{core},\,P_{solid},\,P_{str},\,J]^T.
 \label{eq:surrogate_output_vector}
\end{equation}
Total loss is $L=P_{core}+P_{solid}+P_{str}$, where $P_{str}$ includes the end-length resistance correction. Mechanical loss and 3-D end-winding eddy-current loss are excluded. Current density is $J=I_{rms}/(A_{coil}/24)$ in A/mm$^2$, using the modeled coil area. The implemented gap change also changes slot area and $J$; axial length changes integration depth and winding resistance. Data package D2 gives these settings, the end-length correction and refinement records.

\subsection{Network and Training Configuration}
A shared sample split (seed 42) assigns 80\%/10\%/10\% of the data to training, validation and testing. Separate \textit{StandardScaler} transformations for both streams and outputs are fitted on training data. The test set is reserved for final evaluation.

The regressor uses a \textit{Swish} dense layer, ResNet-SE blocks and five linear outputs. Each architecture receives 60 Optuna trials and ten final seeded fits. Training uses AdamW, learning-rate reduction, early stopping and Eq.~(\ref{eq:dual_loss}); data package D2 records search ranges and epoch limits.

\begin{figure}[!t]\centering
\includegraphics[width=0.96\columnwidth]{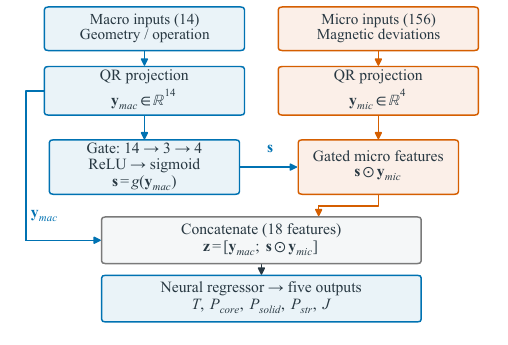}
\caption{Selected DS-DASM: 14 macro coordinates and four gated micro coordinates.}
\label{fig:ds_architecture}
\end{figure}

The three models with lowest validation MAPE in physical units form an averaged ensemble. Test $R^2$ averages the five output-specific values after inverse scaling. Figure~\ref{fig:ds_architecture} shows the selected architecture ($k_{mac}=14$, $k_{mic}=4$, gate width $r=\max(1,\lfloor 14/4\rfloor)=3$). The micro stream represents individual magnet deviations using four learned coordinates. The saved projection matrices satisfy $|R_{ii}|\ge0.1172$ and singular values $\ge0.0648$, safely above the sign threshold in Section~\ref{sec:qr_method}.

\subsection{Architecture Comparisons}
The residual NN, single-stream DASM and DS-DASM share inputs, outputs, data splits, tuning and ensemble selection. The NN uses no reduction; both DASM models use QR. Their tuned capacities differ (Table~\ref{table_ablation}), so the comparison assesses complete architectures.

\begin{figure}[!t]\centering
	\includegraphics[width=0.96\columnwidth]{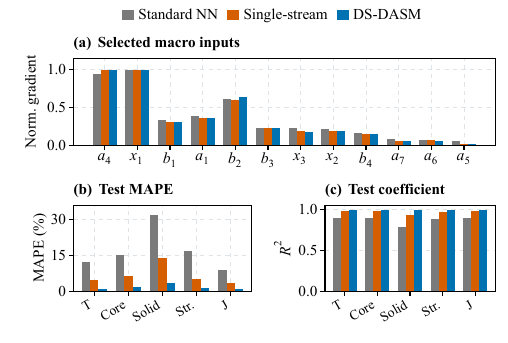}
\caption{Architecture comparison. Top: mean absolute standardized-output gradients over 800 training samples and five outputs, normalized by each model's maximum over 170 inputs; a fixed macro subset is shown. Bottom: ensemble MAPE and $R^2$ on 100 held-out samples.}
	\label{fig:importance}
	\label{fig:testing_accuracy_summary}
\end{figure}

As shown in Fig.~\ref{fig:testing_accuracy_summary}, DS-DASM consistently achieves lower MAPE and higher test $R^2$ across all five response targets. We next fix the backbone and latent dimension to examine the effects of input grouping and gating.

\begin{table}[!t]
	\renewcommand{\arraystretch}{1.02}
	\caption{Network Architectures and Prediction Accuracy}
	\centering
	\label{table_ablation}
	\fontsize{7.2}{8.2}\selectfont
	\setlength{\tabcolsep}{2.4pt}
	\begin{tabular}{p{0.25\columnwidth} p{0.18\columnwidth} p{0.20\columnwidth} p{0.23\columnwidth}}
		\hline\hline
		\textbf{Metrics} & \textbf{NN} & \textbf{Single-stream} & \textbf{DS-DASM} \\ \hline
		Input dimension & $170$ unified & $170$ unified & $14$ mac $+$ $156$ mic \\
		Latent dimension & N/A & $19$ & $14$ mac $+$ $4$ mic \\
		Reduction & $0\%$ & $88.8\%$ & $\textbf{89.4\%}$ \\
		Macro/micro split & $\times$ & $\times$ & \checkmark \\ \hline
		Parameters/member & $279119$ & $123718$ & $455641$ \\
		\textbf{Test $R^2$} & $0.8703$ & $0.9698$ & $\textbf{0.9978}$ \\
		\hline\hline
	\end{tabular}
\end{table}

Three controls use the same 244-unit, three-block ResNet-SE backbone and 18 latent coordinates: single-stream QR, dual-stream QR without gate, and DS-DASM with gate. The single-stream projection maps all 170 inputs to 18 coordinates; the dual-stream projections retain 14 macro and four micro coordinates. All use the original 800/100/100 split, ten seeds ($42+10i$, $i=0,\dots,9$), and the same training and ensemble-selection rules. They were trained on an RTX 4070; data package D4 gives the settings.

\input{table_fixed_controls}

Both dual-stream controls achieve higher test $R^2$ and lower MAPE than the single-stream control (Table~\ref{table_fixed_controls}). Section~\ref{sec:fea_validation} examines how accurately they predict manufacturing-induced changes at fixed designs.

\subsection{Projection Implementation Benchmark}
\begin{figure}[!t]\centering
\includegraphics[width=0.96\columnwidth]{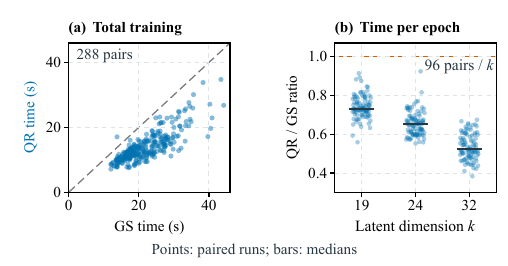}
\caption{QR/GS training cost: (a) total time; diagonal: equality; (b) per-epoch ratios. The 288 matched pairs include 96 per latent dimension; bars mark medians. QR ran first; timings include validation and callbacks.}
\label{fig:qr_paired_benchmark}
\end{figure}

Both operators completed all 288 paired single-stream tests with comparable accuracy (Table~\ref{table_qr_schmidt_efficiency}). The tests shared splits, backbones, hyperparameters and seeds. QR reduced total training time in 287 pairs and time per epoch in all 288 (Fig.~\ref{fig:qr_paired_benchmark}). Time to the best epoch, estimated proportionally from total runtime, was lower in 286 pairs.

\begin{table}[!t]
	\renewcommand{\arraystretch}{1.02}
	\caption{QR and Gram--Schmidt Benchmark}
	\centering
	\label{table_qr_schmidt_efficiency}
	\fontsize{7.2}{8.2}\selectfont\setlength{\tabcolsep}{3pt}

		\begin{tabular}{l c c c}
			\hline\hline
			\textbf{Metric} & \textbf{QR} & \textbf{Gram--Schmidt} & \textbf{Observation} \\ \hline
			Hard success rate & $288/288$ & $288/288$ & Comparable \\
			Mean validation MAPE & $18.26\%$ & $18.26\%$ & Comparable \\
			Mean test $R^2$ & $0.8029$ & $0.8028$ & Comparable \\
			Mean training time & $14.03$ s & $22.00$ s & $36.2\%$ lower \\
			Mean time per epoch & $0.089$ s & $0.143$ s & $37.6\%$ lower \\
			Mean time to best (est.) & $10.71$ s & $16.75$ s & $36.1\%$ lower \\
			\hline\hline
		\end{tabular}
\end{table}

\subsubsection{Response-evaluation and study cost}
Replaying identical inputs for $K$ candidate evaluations and $M$ manufacturing scenarios requires $KM$ response evaluations with either FEA or a surrogate. The corresponding cost estimate is
\begin{equation}
\begin{aligned}
 t_{FEA}&=KM\tau_F,\\
 t_{sur}&=N_D\tau_D+N_V\tau_V+t_{fit}+K\tau_{sur}(M)+t_{other}.
\end{aligned}
\label{eq:evaluation_cost}
\end{equation}
Here $N_D,N_V$ count dataset/validation solves with mean times $\tau_D,\tau_V$; $\tau_F$ is the replay solve time. $t_{fit}$ covers tuning and training, $\tau_{sur}(M)$ is batch prediction time, and $t_{other}$ covers statistics, search and reporting.

With $K=10050$ and $M=8192$, FEA replay would require 82,329,600 solves. The measured CPU search and 100000-scenario reporting for 100 designs took 42.4--43.9 min. Median prediction times for the same 8192 inputs were 0.160/0.119/0.251 s for NN/single-stream/DS-DASM ensembles. Dataset construction used 1000 FEA cases; the distribution and local checks used 3294 more. Total FEA and model-building times were not recorded. Data package D3 gives the cost components and hardware.

\subsection{Surrogate-Assisted Design Studies}
\label{sec:robust_assessment}
The main design application uses DS-DASM with CVaR optimization to improve performance under adverse manufacturing deviations. A supplementary study examines dispersion at matched mean performance.

\begin{figure*}[!t]
\centering
\includegraphics[width=0.96\textwidth]{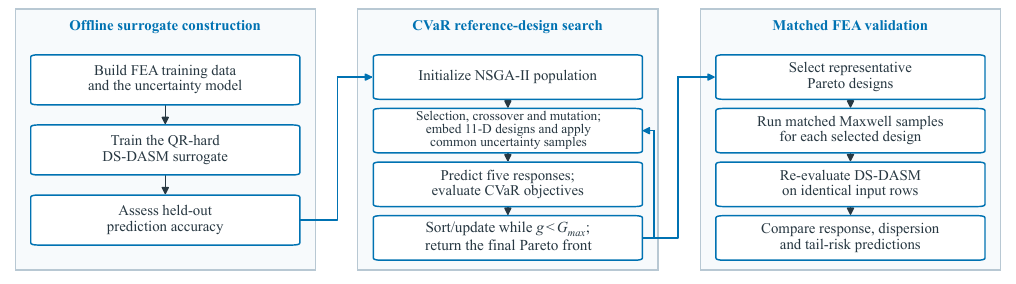}
\caption{CVaR optimization and paired FEA validation; $g$ is the generation index.}
\label{fig:reference_workflow}
\end{figure*}

\begin{figure}[!t]
\centering
\includegraphics[width=0.90\columnwidth]{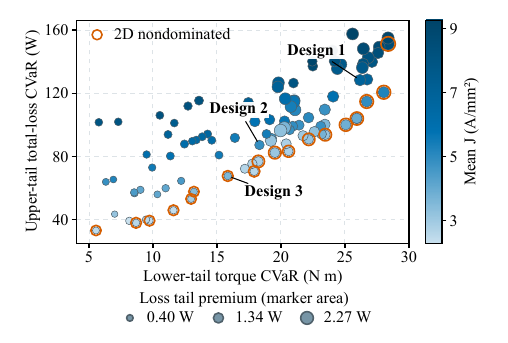}
\caption{Torque--loss Pareto projection ($\alpha=0.95$): lower-tail torque versus upper-tail loss. All 100 five-objective solutions are shown. Rings: 2-D nondominance; color: mean $J$; area: loss CVaR minus mean loss; labels: FEA designs. Designs 1--3 correspond to archived IDs 013, 056 and 066.}
\label{fig:pareto_front}
\end{figure}

\subsubsection{CVaR-based design optimization}
For each candidate geometry, DS-DASM predicts responses across manufacturing scenarios. CVaR averages the most adverse responses to guide the search \cite{chaudhuri_risk-based_2020,rockafellar_optimization_2000}. The optimization and FEA validation workflow is shown in Fig.~\ref{fig:reference_workflow}. For scenario responses $y_i=Y(\mathbf d,\mathbf{u}_i;\mathbf c)$, let $\widehat q_p(Y)$ be the linearly interpolated empirical $p$-quantile. The implemented tail averages are
\begin{equation}
\begin{aligned}
 \widehat C_\alpha^{\pm}(Y)
 &=\frac{1}{|\mathcal I_\alpha^{\pm}|}
       \sum_{i\in\mathcal I_\alpha^{\pm}}y_i,\\
 \mathcal I_\alpha^+&=\{i:y_i\ge\widehat q_\alpha(Y)\},\\
 \mathcal I_\alpha^-&=\{i:y_i\le\widehat q_{1-\alpha}(Y)\}.
\end{aligned}
\label{eq:empirical_cvar}
\end{equation}
Here $\alpha=0.95$ retains approximately the worst 5\% of responses, including quantile ties. The nondominated sorting genetic algorithm II (NSGA-II) minimizes $-\widehat C^-_\alpha(T)$, the three loss-component $\widehat C^+_\alpha$ values, and mean current density. Reported total-loss CVaR is computed after summing $L=P_{core}+P_{solid}+P_{str}$ within each scenario.

Figure~\ref{fig:pareto_front} shows the torque--total-loss projection of all 100 retained designs. Designs 013, 056 and 066 represent the high-torque, intermediate and lower-loss regions. Paired FEA on shared manufacturing scenarios checks their predicted response distributions and CVaR ordering in Section~\ref{sec:fea_validation}. Data package D3 gives their metrics, geometries and search settings.

\subsubsection{Supplementary validation at matched means}
\label{sec:matched_c_method}
A lower loss CVaR can result from a lower mean or smaller fluctuations. To examine fluctuations separately, the supplementary study matches mean torque and loss while minimizing their SDs \cite{Lei2021ComparativeRobust,Lei2021MultiobjectiveRobust,Mun2021MotorRBDO}.

Six starting geometries $\mathbf d_b$ come from nominal-loss (N) and fixed-allowance (S) searches for this machine, using seeds 42--44. At the means of $b$, T targets torque SD alone, while B targets both torque and loss SDs. C checks how far mean loss can decrease while retaining mean torque. The joint-SD search is then repeated at the means of C, yielding $R_C$, to compare dispersion at this improved performance level.

The frozen DS-DASM ensemble predicts torque, core loss and solid loss; FEA-checked analytical relations supply current density and corrected winding loss.

Candidate and reference share scenarios for empirical means $\widehat\mu$ and SDs $\widehat\sigma$ (divisor $N$). For $R_C$, the larger SD ratio is minimized:
\begin{equation}
\begin{aligned}
 \min_{\mathbf d,t}\quad &t\\
 \mathrm{s.t.}\quad
 &\widehat\sigma_T(\mathbf d)\le t\widehat\sigma_T(\mathbf d_C),\quad
  \widehat\sigma_L(\mathbf d)\le t\widehat\sigma_L(\mathbf d_C),\\
 &\widehat\mu_T(\mathbf d)=\widehat\mu_T(\mathbf d_C),\quad
  \widehat\mu_L(\mathbf d)=\widehat\mu_L(\mathbf d_C),\\
 &\widehat U_J(\mathbf d,\mathbf d_C)\le0,\quad J_0(\mathbf d)\le J_\star,\quad
  \mathbf d\in\mathcal D .
\end{aligned}
\label{eq:matched_c_problem}
\end{equation}
Here $t<1$ means that both SDs decrease at unchanged means; $\mathbf d_C$ is feasible at $t=1$. B uses $\mathbf d_b$ as its reference, and T minimizes torque SD alone. The domain $\mathcal D$ follows Table~\ref{table_vars}. The constraint $\widehat U_J$ bounds paired mean-$J$ increase; $J_0$ is nominal current density and $J_\star=6.914979$ A/mm$^2$ is the research reference cap.

Local searches use sequential least-squares programming with common geometry bounds and manufacturing distributions. To balance search cost and sampling precision, separate sets of 8192, 32768 and 100000 scenarios support search, selection and confirmation, respectively. The larger selection and confirmation sets improve the precision of mean and SD comparisons. Data package D5 gives the three-start settings, $\widehat U_J$, mean-equivalence bands and stopping rules. Section~\ref{sec:fea_validation} reports the SD comparisons and paired local FEA checks of predicted sensitivities, testing whether DS-DASM resolves manufacturing-response differences between nearby designs.

\section{FEA Validation and Local Robustness Assessment}
\label{sec:fea_validation}
We first compare DS-DASM predictions with FEA across manufacturing scenarios, then test the contributions of the gate and QR projection. Paired FEA of an optimized design and its reference checks whether the predicted reduction in performance variation is recovered.

\subsection{Response and Tail-Risk Accuracy}
Each CVaR reference design was evaluated on 1000 manufacturing scenarios generated after optimization and independently of training. Maxwell and the original DS-DASM ensemble received identical inputs for all 3000 cases.

\begin{figure}[!t]
\centering
\includegraphics[width=0.96\columnwidth]{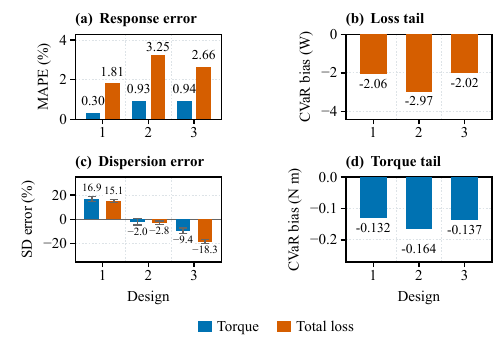}
\caption{DS-DASM errors against FEA: (a) MAPE; (b) loss-CVaR bias; (c) SD error $100(\sigma_{DS}/\sigma_{FEA}-1)$, divisor $N$; (d) torque-CVaR bias. Biases: DS-DASM minus FEA, $\alpha=0.95$. Designs 1--3 follow Fig.~\ref{fig:pareto_front}; 1000 paired scenarios/design. Error bars in (c): pointwise 95\% paired-bootstrap intervals, 5000 resamples; sampling uncertainty only.}
\label{fig:conditional_validation}
\end{figure}

Pooled torque and total-loss MAPE were $0.73\%$ and $2.58\%$, respectively (Fig.~\ref{fig:conditional_validation}). Torque MAPE remained below 1\% at each design. DS-DASM also preserved the FEA CVaR ordering across these three designs, supporting their relative risk comparison. Upper-tail total loss was underestimated by 2.016--2.970 W; relative SD-error magnitudes reached 16.93\% for torque and 18.30\% for loss.

\begin{figure}[!t]
\centering
\includegraphics[width=0.96\columnwidth]{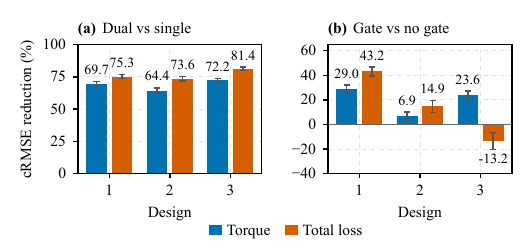}
\caption{Architecture effects on cRMSE for Designs 1--3 in Fig.~\ref{fig:pareto_front}. (a) Dual-stream/no gate versus single-stream. (b) Gate versus no gate. Positive values indicate lower error; whiskers: pointwise 95\% paired-bootstrap intervals, 1000 FEA scenarios/design.}
\label{fig:local_resolution}
\end{figure}

\subsection{Controlled Architecture Validation}
To examine manufacturing fluctuations, centered RMSE removes the separate predicted and FEA means at each design before comparing their responses. For each paired scenario, we compare the predicted and FEA departures from those means. The resulting error measures how accurately the model follows manufacturing-induced changes in torque and loss.

With the backbone and total latent dimension fixed, splitting the inputs into two ungated streams reduced torque cRMSE by 64.4--72.2\% and loss cRMSE by 73.6--81.4\% relative to single-stream QR (Fig.~\ref{fig:local_resolution}(a)). The reductions occurred at all three designs and in every one of the ten matched-seed comparisons. Reserving separate coordinates for the two input groups therefore improved prediction of manufacturing-induced fluctuations.

Adding the gate further reduced torque cRMSE by 6.9--29.0\% at all three designs. Loss cRMSE fell by 14.9--43.2\% at 013 and 056 and rose by 13.2\% at 066 (Fig.~\ref{fig:local_resolution}(b)). The gate improved scenario-wise response prediction in five of the six design--response pairs.

A separate CPU control study found that QR projections reduced torque and loss cRMSE by 7.4--25.3\% and 15.1--40.0\%, respectively, relative to unconstrained linear projections with the same gate and backbone. Data package D4 reports both studies and their complete mean, SD and tail statistics.

\begin{figure}[!t]
\centering
\includegraphics[width=0.98\columnwidth]{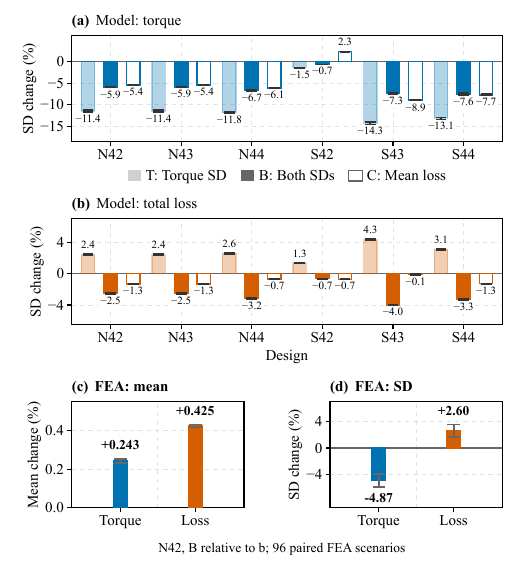}
\caption{Dispersion changes relative to $b$. (a), (b) Model SD changes on 100000 shared scenarios; black error bars: family-adjusted 95\% intervals. (c), (d) N42 B/$b$ FEA mean and SD changes on 96 paired scenarios. Gray error bars: paired-$t$/log-SD influence-function CIs, 99.375\% each (Bonferroni divisor 8); sampling uncertainty only.}
\label{fig:dispersion_controls}
\end{figure}

\subsection{Optimization Results and Paired FEA Comparison}
Scheme B seeks to reduce torque and loss SDs while matching the means of the original reference design $b$. In the frozen model, B reduced these SDs by 0.69--7.56\% and 0.66--3.99\%, respectively, while satisfying the mean-equivalence and current-density criteria (Fig.~\ref{fig:dispersion_controls}(a), (b)). The six references are seed-dependent designs of the same machine; the complete T/B/C comparisons are retained in Data package D5.

To test this prediction directly, the N42 B/$b$ pair was evaluated by FEA under 96 shared manufacturing scenarios. The simulations used 1000 rpm, 8 A phase-current RMS, and the original Normal B--H material model. Each run used 0.8-mm mesh-length limits, 120 steps per electrical cycle and four cycles. Responses were averaged over the second cycle, and manufacturing SD was calculated across the 96 scenarios with divisor $N$.

FEA showed a 4.87\% reduction in torque SD and a 0.243\% increase in mean torque (Fig.~\ref{fig:dispersion_controls}(c), (d)). Mean loss increased by 0.425\%, and loss SD increased by 2.60\%. B therefore produced more consistent torque at the cost of higher and more variable losses. The mean changes exceeded the prescribed equivalence bands of $\pm0.01228$ Nm and $\pm0.06815$ W, so the original requirement of reducing both SDs at matched means was not met. Current density satisfied its constraints, and the analytical winding loss agreed with FEA.

The SD changes retained their directions across cycles 2--4. On eight preselected perturbed pairs, increasing the time resolution to 240 steps per cycle left the SD changes nearly unchanged. At this time resolution, refining the mesh from 0.8 to 0.6 mm changed the torque-SD reduction from 4.05\% to 2.93\% and the loss-SD increase from 3.05\% to 1.84\%. These checks preserved the B/$b$ ordering of torque and loss SDs.

The supplementary $C/R_C$ comparison matched both means of C, whose mean loss was lower than that of $b$. Its predicted SD reductions were very small, and local FEA with mesh refinement did not give a consistent candidate ranking (data package D5).

\section{Prototype Validation}
\label{sec:experiments}
The FEA evaluations in Section~\ref{sec:fea_validation} quantify performance variations under simulated manufacturing deviations. To confirm that the simulation fidelity reflects physical hardware behavior, experimental testing was conducted on a custom-built 24-slot/26-pole Halbach PMSM prototype. Table~\ref{tab:prototype_drawing} lists the nominal dimensions, electromagnetic materials, and specified tolerances from the final manufacturing drawings.

\begin{table}[!t]\centering
\caption{Prototype Specifications}
\label{tab:prototype_drawing}
\fontsize{7.2}{8.3}\selectfont\setlength{\tabcolsep}{3pt}
\begin{tabular}{ll}\hline\hline
Quantity & Specification\\\hline
Stator slots / rotor poles & 24 / 26\\
Magnet segments / grade & 78 / N42H\\
Stator outer radius & $80.1\pm0.2$ mm\\
Magnet inner radius & $81.1\pm0.1$ mm\\
Nominal radial air gap & $1.0$ mm\\
Iron-core stack / stacking factor & $50\pm0.5$ mm / 0.95\\
Lamination grade / thickness & M270-35A / 0.35 mm\\
Magnet axial length & $50\pm0.1$ mm\\
Side-segment magnetization direction$^{a}$ & $59.55^\circ$\\\hline\hline
\end{tabular}
\par\smallskip\raggedright\fontsize{6.6}{7.5}\selectfont
$^{a}$Relative to the segment's own central radius; the assembled angle to the central segment is $64.13^\circ$. Geometric arc-angle tolerances are not magnetization-angle measurements.
\end{table}

\begin{figure}[!t]
\centering
\includegraphics[width=0.98\columnwidth]{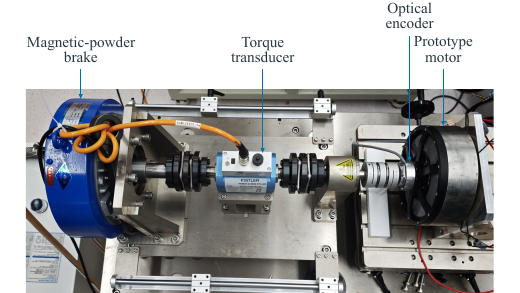}
\caption{Prototype load-test bench.}
\label{fig:experimental_setup}
\end{figure}

The experimental protocol encompasses open-circuit back-EMF characterization and loaded dynamometer testing. As illustrated in Fig.~\ref{fig:experimental_setup}, the loaded test bench couples the prototype motor to an adjustable magnetic-powder brake via an inline dynamic torque transducer and optical encoder. The brake imposes controlled load torque, while the transducer measures instantaneous shaft torque. Open-circuit measurements were conducted on a separate servo-driven test rig and recorded with a Tektronix MSO46 digital oscilloscope.

\begin{figure}[!t]
\centering
\includegraphics[width=0.98\columnwidth]{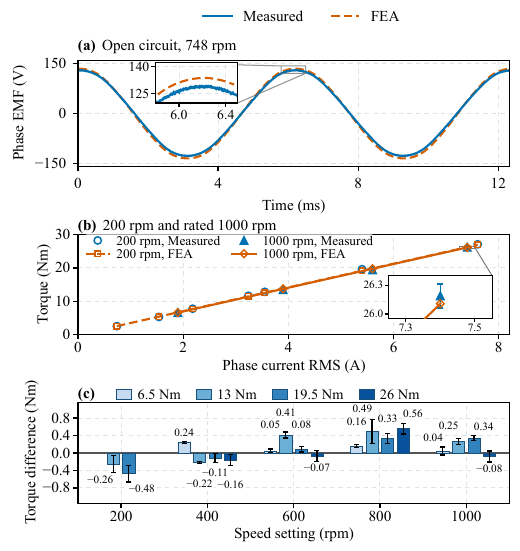}
\caption{Prototype validation. (a) Phase back-EMF, 748 rpm. (b) Torque--current, 200/1000 rpm. (c) FEA-minus-measured torque; 6.5/26 N\,m untested at 200 rpm. Whiskers: within-record measured SD.}
\label{fig:prototype_validation}
\label{fig:experimental_bemf}
\label{fig:experimental_load}
\end{figure}

For the open-circuit test, line and phase voltages were recorded at seven nominal speeds from 187 to 1312 rpm. Each channel capture contained 200000 samples at 500 kHz. Fundamental RMS and harmonic amplitudes were obtained by Fourier integration over complete electrical cycles. These quantities describe the voltage level and harmonic content of the measured waveform. The 748-rpm trace is the middle of the seven speed settings.

Measured fundamental-RMS phase back-EMF was 4.82--6.05\% below FEA, with a line-voltage deficit of 4.90--5.60\%. Measured THD over harmonics 2--50 remained below 0.86\%, differing from FEA by at most 0.129 percentage points. As shown in Fig.~\ref{fig:prototype_validation}(a), the 748-rpm phase waveform exhibits close agreement in shape, with FEA slightly overestimating the fundamental crest.

Load tests covered 23 points in five speed groups (200--1000 rpm). Each FEA run used the RMS phase current converted from the corresponding measured $I_d$ and $I_q$. Figure~\ref{fig:prototype_validation}(b) compares torque and current at the 200/1000 rpm settings; (c) shows torque differences by speed and load. Across all points, mean absolute relative, mean absolute and maximum absolute torque differences were 1.55\%, 0.212 Nm and 0.556 Nm, respectively, without mechanical-loss correction.

The manufacturer confirmed assembled air-gap and axial-length tolerances within the modeled $\pm0.1$ and $\pm0.5$ mm bounds, respectively. The supplier reported that remanence variation and magnetization-angle errors could not be quantified with its available testing methods. Their modeled bounds therefore follow the literature cited in Section~\ref{sec:manufacturing_case}. The physical prototype includes three-dimensional effects and actual manufacturing deviations. Agreement with FEA in back-EMF shape and loaded torque (1.55\% mean absolute relative error) supports the accuracy of the electromagnetic model adopted in Section~\ref{sec:fea_validation} at the tested operating points.

\section{Conclusion}
DS-DASM uses separate QR projections for the two input groups and conditions the influence of magnet deviations on geometry and operating state. The analysis bounds local changes in the projections and fused features under the stated assumptions.

In the Halbach case, separate streams improved fluctuation predictions at all three designs. Gating further improved five of six design--response pairs. FEA reproduced the predicted CVaR ordering of the three designs. In the separate N42 B/$b$ comparison, B reduced torque variability but increased mean loss and loss variability. Prototype measurements supported the electromagnetic model at the tested operating points. Future work will address closely spaced Pareto candidates and localized asymmetric defects.

\section*{Acknowledgment}
The authors used Google Gemini for English editing and OpenAI Codex to format and label figures, write parts of the research code, and edit and typeset this preprint. The authors take responsibility for the manuscript, figures, and code.

\section*{Data and Code}
D1--D5 refer to directories in the authors' data and code archive, which is separate from this preprint.


\bibliographystyle{IEEEtran}
\bibliography{main}

\end{document}

%% file: table_domains.tex
\begin{table}[!t]\centering\fontsize{7.2}{8.2}\selectfont
\renewcommand{\arraystretch}{1.01}\setlength{\tabcolsep}{3pt}
\caption{Training, Design and Tolerance Ranges}
\label{table_vars}
\begin{tabular}{lll}\hline\hline
Parameter & Training span & Design / uncertainty \\ \hline
$a_1$ (mm) & [15, 25] & [15, 25] \\
$a_2$ (mm) & [0.8, 1.8] & [1, 1.8] \\
$a_3$ (mm) & [0.8, 1.8] & [1, 1.8] \\
$a_4$ (mm) & [2, 8] & [2, 6] \\
$a_5$ (mm) & [5, 15] & [5, 15] \\
$a_6$ (mm) & [0, 1] & [0, 1] \\
$a_7$ (mm) & [0, 0.5] & [0, 0.5] \\
$b_1$ (deg) & [4.5, 10.5] & [4.5, 9] \\
$b_2$ (deg) & [4.5, 10.5] & [6, 10.5] \\
$b_3$ (deg) & [25, 65] & [25, 65] \\
$b_4$ (deg) & [4.15, 9.69] & [4.15, 9.69] \\
$x_1$ (A) & [5, 15] & $8$ (fixed) \\
$x_2$ (mm) & [45, 55] & $50\pm0.5$ \\
$x_3$ (mm) & [0.7, 1.3] & $1.0\pm0.1$ \\
$u_3$ (deg), 78 variables & $[-6,6]$ & $[-3,3]$ \\
$u_4$ (ratio), 78 variables & $[0.9,1.1]$ & $[0.95,1.05]$ \\
\hline\hline\end{tabular}
\par\vspace{0.5mm}\begin{minipage}{\columnwidth}\fontsize{7.2}{8.2}\selectfont
Training spans enclose observed input minima/maxima, rounded outward. Only $a_1$--$a_7$ and $b_1$--$b_4$ are optimized. $x_2,x_3$ vary around fixed nominal values during robust evaluation; $u_3,u_4$ use the independent distributions defined in the text. \end{minipage}
\end{table}

%% file: table_fixed_controls.tex
\begin{table}[!t]
\centering
\caption{Matched Architecture Comparison}
\label{table_fixed_controls}
\fontsize{7.2}{8.2}\selectfont
\setlength{\tabcolsep}{2.4pt}\renewcommand{\arraystretch}{1.02}
\begin{tabular}{lrrr}
\hline\hline
Control & Parameters & Test $R^2$ & Ensemble MAPE \\
 & & Mean $\pm$ SD & (\%) \\ \hline
Single QR & 457820 & $0.95869\pm0.00592$ & 6.381 \\
Dual QR, no gate & 455580 & $0.99693\pm0.00045$ & 1.822 \\
DS-DASM & 455641 & $0.99735\pm0.00025$ & 1.593 \\
\hline\hline
\end{tabular}
\par\vspace{1mm}\begin{minipage}{\columnwidth}\fontsize{7.2}{8.2}\selectfont
Test $R^2$: mean $\pm$ sample SD of ten fits. Each ensemble averages the three members with lowest validation MAPE. Metrics average five outputs over 100 test rows. All controls use 18 latent coordinates and the same backbone. Optimization uses the DS-DASM ensemble in Table~\ref{table_ablation}.
\end{minipage}
\end{table}